\documentclass[preprint,nofootinbib,aps,superscriptaddress]{revtex4-2}
\usepackage{mathtools}
\usepackage{array}
\usepackage{tabularx}
\usepackage{diagbox}
\usepackage{tikz}
\usepackage{relsize}
\usetikzlibrary{decorations.pathmorphing}
\usepackage{amsmath,bm,amssymb,amsfonts,dcolumn,color,graphicx,latexsym,epsfig}
\usepackage{rsfso}
\usepackage[pagebackref=false, colorlinks=true]{hyperref}
\definecolor{reddish}{rgb}{0.9,0.3,0.0}  
\definecolor{blueish}{rgb}{0.1,0.1,1}
\hypersetup{
colorlinks=true,
linkcolor=reddish,
filecolor=reddish,      
urlcolor=magenta,
citecolor=blueish,
}
\usepackage{multirow}
\usepackage{float}
\usepackage{booktabs}
\usepackage{mathrsfs}
\usepackage{caption}
\usepackage{gensymb}
\usepackage{caption, threeparttable}
\usepackage{physics}
\usepackage{comment}
\usepackage{subfig}
\usepackage[justification=raggedright,singlelinecheck=false]{caption}
\usepackage{orcidlink}
\usepackage{pifont}
\usepackage{bigints}
\begin{document}

\title{Static tidal Love numbers of Bronnikov--Ellis wormholes}

\author{Bhaskar Mondal}
\email{bhaskar712146@gmail.com}
\affiliation{Department of Physics, Indian Institute of Technology Kharagpur, Kharagpur 721302, India}

\author{Soumya Jana}
\email{soumyajanaphysics@gmail.com}
\affiliation{Department of Physics, Sitananda College, Nandigram 721631, India}

\author{Sayan Kar}
\email{sayan@phy.iitkgp.ac.in}
\affiliation{Department of 
Physics, Indian Institute of Technology Kharagpur, Kharagpur 721302, India}


\begin{abstract}
\noindent We obtain closed form, analytical expressions for the static tidal Love numbers of the Bronnikov--Ellis
wormhole geometry under scalar and axial gravitational perturbations, employing
appropriate continuity and boundary conditions. 
The behavior of the  non-zero static Love numbers w.r.t. the angular momentum $L$
is briefly analysed and some consequences thereof are also presented. We conclude 
by discussing the static tidal Love numbers of a related black hole geometry, 
known to arise in the context of braneworld gravity.
\end{abstract}

\maketitle
\newpage
\section{Introduction}

\noindent Tidal response of gravitational systems (eg. compact objects, black holes etc.) has been a topic of active current research over the last
couple of decades or so \cite{Hinderer_2008,schwarzschild-tln,Damour,Kol2012,Pani,Cardoso,Mendes_2017,LeTiec,ChakrabortyMaggio,RodriguezSantoniSolomon, chakraborty2026}. In particular, the connection of such studies
with the physics of gravitational waves and associated, ongoing observational
efforts across the world, has enhanced their relevance to a large extent
\cite{flanagan-hinderer}. The first direct measurement of static tidal Love numbers
(TLN) appeared in analysis of the binary neutron star event GW170817 \cite{Abbottetal2017} and has
inspired continued studies and progress till date.

\noindent The origins of studies on tidal response lie in the works of Love
\cite{love} and Shida \cite{Shida} more than a century ago. They introduced the quantities $h$, $k$ and
$l$ (Love numbers) while analysing the elastic response of the Earth to tides. Subsequently, Chandrasekhar \cite{Chandra1933} addressed the tidal problem for distorted polytropes. Much later, in the context of gravitational physics, the work
of Hinderer \cite{Hinderer_2008} on tidal response of neutron stars laid the
foundation of subsequent research along similar lines, particularly 
on the possibility of constraining tidal Love numbers using gravitational wave observations \cite{flanagan-hinderer}.
Several articles on the topic of Love numbers have appeared in the literature in recent times. They include discussions on aspects of a hidden symmetry (ladder symmetry) and its connection with
Love numbers of four dimensional black holes\cite{Charalambous,Hui2022,Charalambous2022,Berens2023,Rai2024,Sharma,Luca2025,Chanchal,Luca,Berens2026,ghosh2026universalladderstructurescales}, the case of black holes in higher dimensions \cite{Kabir,David,Charalambous2023,Rodriguez2023,Kol2012,Hui2026}, modified theories of gravity and the effective field theory approach \cite{VitorKimura,Cano2025} (see earlier work in \cite{Porto2006,Goldberger,PORTO,Endlich}). A rigorous theoretical background on this area of research may be found in the well-known text 
by Poisson and Will \cite{Poisson_Will_2014}.

\noindent  Tidal response of black holes in general relativity (GR) has been a topic of recent research interest. In 4D GR, the static tidal response of a Schwarzschild black hole can be calculated analytically under  scalar, polar and axial gravitational perturbations. Imposing regularity of the perturbations at the event horizon ensures that their asymptotic expansions at spatial infinity contain only the growing modes associated with the externally applied tidal fields, with no decaying modes corresponding to induced multipole moments, thereby implying vanishing static TLNs for the Schwarzschild black hole \cite{schwarzschild-tln,Damour,Kol2012,FangHua,Hui2021}. Further, for the
rotating Kerr black hole too the TLNs \cite{kerr-tln,Poisson2015,LeTiec,Charalambous2021} have been shown to be zero. One reason behind the zero values is the fact that
both Schwarzschild and Kerr are vacuum gravitational fields and by analogy with electromagnetism where the susceptibility is the analog of the tidal Love number, one can say there is no possibility of `gravitational polarisability' in the absence of matter. However, when the vacuum assumptions are relaxed, nonzero Love numbers are found for black holes in modified theories of gravity and/or in the presence of matter fields \cite{Cardoso,cardoso2020,NTLN_magnetic}. In particular, recent studies have investigated the tidal response of regular black holes and found generally nonvanishing Love numbers \cite{Lehner2025,wang2026}.

\noindent Apart from stars and black holes, it is of interest to see whether the
tidal response and Love numbers of various other hypothetical astrophysical objects (so-called black hole mimickers) 
can be found. There has been some effort in this direction by
various authors \cite{Cardoso,Uchikata,Sennett,Pani,Tan,Giri,parampreet2025a,parampreet2025b,Biswas,Solodukhin}. In most cases, exact closed-form analytical expressions for the TLNs are difficult to obtain because the underlying linear perturbation equations are not exactly solvable, necessitating  approximate analytical computations.
Our aim in this work is
to investigate the static TLNs for a well-known
mimicker --a wormhole geometry known as the Bronnikov--Ellis wormhole \cite{Bronnikov1973}, \cite{Ellis1973}.
 Till date, the tidal response of wormhole spacetimes has been investigated in a limited number of studies, using both numerical and perturbative analytical approaches \cite{Cardoso}, \cite{Biswas,Tan,Solodukhin}. 
 In earlier work, it has been shown that the Love number of a thin-shell traversable Schwarzschild wormhole is non-vanishing once the region on the other side of the throat is assumed to be free of external static tidal fields \cite{Cardoso}. In our work here, we analyze the scalar and axial perturbations of the Bronnikov-Ellis wormhole using 
 similar conditions and obtain closed-form solutions
 from which we can find the TLNs. After imposing the continuity conditions at the throat and requiring (as mentioned above) the absence of a static external tidal field in one asymptotic region, we get non-zero tidal Love numbers for both scalar and axial perturbations. 
 We also obtain the TLNs using other boundary conditions (which are perhaps somewhat mathematical in nature) and demonstrate
 that they could be different as well as non-zero.

\noindent Our paper is organised as follows: In Sec.{II}, we 
quickly review the Bronnikov--Ellis wormhole geometry from past literature.
Sec.{III} discusses the  analytical solutions of the scalar and axial perturbation equations and computation of the corresponding static TLNs for the Bronnikov-Ellis wormhole. In Sec. {IV}, we investigate the massless braneworld black hole  (or the $M=0$ Reissner--Nordström geometry with an `imaginary' charge \footnote{Note that the term `imaginary' charge corresponds a purely mathematical analogy between the RN geometry and the braneworld black hole geometry considered in Sec. IV.  It does not imply a direct physical or observational equivalence}), and calculate its scalar and axial static tidal Love numbers analytically. Finally, Sec. {V} presents our conclusions with some future directions. Throughout the paper, we set $c=G=1$ and $L$ denotes the multipole order.

{\section{Bronnikov-Ellis wormholes}}
\noindent To describe the generic, static, spherically symmetric traversable wormhole, we consider the following line element \cite{Morris},
\begin{eqnarray}
ds^{2} = -e^{2\psi(r)}dt^{2} +\frac{dr^{2}}{1-\frac{b(r)}{r}} +r^{2} \left( d\theta^{2} +\sin^{2}\theta d\phi^{2} \right)
 \label{wormhole-metric-ansertz} 
\end{eqnarray}
\noindent where $\psi(r)$ is the redshift function and $b(r)$ is the shape function. The functions $\psi(r)$ and $b(r)$ must satisfy several geometrical requirements (listed below) for the spacetime to represent a Lorentzian traversable wormhole \cite{Morris}. 
\vspace{0.2cm}
\begin{itemize}
    \item First, to ensure the absence of an event horizon and allow two-way traversal through the wormhole, the redshift function must remain finite everywhere so that $e^{2\psi(r)}$ never vanishes.
    \item Second, the wormhole throat is located at $r=b_{0}$ where, $b\vert_{r=b_0}=b_{0}$ with the condition $\frac{b(r)}{r}\leq 1, \forall     r\geq b_{0}$.
    \item Finally, asymptotic flatness requires $\psi\rightarrow 0 \,\,\text{and} \,\,\frac{b(r)}{r}\rightarrow 0 \,\,\text{as}\,\, r\rightarrow \infty$.
\end{itemize}
\noindent The first exact traversable Lorentzian wormhole solution of Einstein's field equations was independently discovered by Bronnikov~\cite{Bronnikov1973} and Ellis~\cite{Ellis1973} in 1973, well before the seminal work of Morris and Thorne on traversable wormholes \cite{Morris}. The spacetime is static, spherically symmetric and horizon-less, and is supported by a minimally coupled phantom scalar field with a negative kinetic energy. In the ultrastatic limit \footnote{In an ultrastatic spacetime, static observers experience proper time identical to the coordinate time.}, characterized by a vanishing redshift function $\psi(r)=0 \,\,\text{and the shape function chosen as} \,\,b(r)=\frac{b_{0}^2}{r} $, the resulting geometry represents one of the simplest realizations of a Morris-Thorne wormhole. The line element is given as 
\begin{eqnarray}
ds^{2} = -dt^{2} +\frac{dr^{2}}{1-\frac{b_{0}^2}{r^2}} +r^{2} \left( d\theta^{2} +\sin^{2}\theta\,d\phi^{2} \right). \label{BE in radial} 
\end{eqnarray} 
\noindent Here, the radial coordinate covers the domain $b_0\leq r\leq\infty$.
The inherent simplicity of the geometry has made the Bronnikov–Ellis wormhole a valuable example for 
investigating diverse aspects \cite{SayanSahdev,Das2005,DuttaRoy2020,Volkov,Kar} analytically, including our interest in this work,
i.e.  the static tidal Love number (TLN). For our purpose later, it is convenient to introduce the proper radial coordinate $\ell$. Using the transformation $r^2=\ell^2+b_0^2$, the above line element is therefore rewritten as,
\begin{eqnarray}
ds^{2} = -dt^{2} +d\ell^{2}+(\ell^{2}+b_0^2 )\left( d\theta^{2} +\sin^{2}\theta\,d\phi^{2} \right). \label{BE in proper}
\end{eqnarray} 
\noindent Here, $\ell\in(-\infty,\infty)$ covers two asymptotically  flat regions, with $\ell=0$ corresponding to the throat $r=b_0$. For the zero ADM mass ($M_{ADM}=0$) Bronnikov-Ellis spacetime~\eqref{BE in proper}, the source phantom scalar field is given by \cite{Kar},
\begin{eqnarray}
\phi_0(\ell)=\arctan\frac{\ell}{b_0}-\frac{\pi}{2}
\label{123}
\end{eqnarray}
\noindent We now recall the total action, for which the emergent field equations have the above-mentioned line element as a solution,
\begin{eqnarray}
S = S_{EH} + S_{\phi_{0}}
= \int \frac{\sqrt{-g}\, R\,}{16\pi}\, d^4x
+ \int \sqrt{-g}\, \partial_\nu \phi_{0} \, \partial^\nu \phi_{0}\, d^4x
\label{eq:action-EH-Phantom}
\end{eqnarray}
\noindent where, $S_{EH}$ is the standard Einstein-Hilbert gravity action, and $S_{\phi_{0}}$ represents the phantom scalar matter action. Due to the opposite sign in 
second term in $S_{\phi_{0}}$ (usual sign in our chosen metric signature is minus), we end up with a negative kinetic energy field, known as a phantom field. In an orthonormal non-coordinate (frame) basis, the energy-momentum tensor of this phantom scalar field $\phi_{0}$, is obtained from the Einstein field equations, $G_{ab} =8\pi T_{ab}$. Assuming $T^a{}_{b}=\text{diag}(-\rho(\ell),p_r(\ell),p_t(\ell),p_t(\ell))$, we have,
\begin{eqnarray}
\rho=-\frac{1}{8\pi}\frac{b_{0}^{2}}{(\ell^2+b_0^2)^2}=p_{r} ,\quad \quad p_{t}=\frac{1}{8\pi}\frac{b_{0}^{2}}{(\ell^2+b_0^2)^2}
\label{stress-energy-in-proper}
\end{eqnarray}
\noindent From the above expressions, it is clear that the phantom scalar field violates the Null Energy Condition as well as the Weak Energy Condition (WEC) in the entire range of $\ell$. Recall that the WEC is given as:
\begin{eqnarray}
\rho(\ell) \geq 0, \qquad
\rho(\ell) + p_r(\ell) \geq 0, \qquad
\rho(\ell) + p_t(\ell) \geq 0
\end{eqnarray}
and the NEC involves the last two inequalities.

\noindent  In the next section, we discuss the scalar and axial perturbations about this spacetime and extract the corresponding static tidal Love numbers by following
standard methods.

\section{ Static Tidal Love numbers}

{\subsection{Scalar Perturbation}}
\noindent To investigate static scalar response, we consider a minimally coupled test scalar field $\Psi$ on this background geometry \eqref{BE in proper}. The equation of motion for the test scalar field $\Psi$ is governed by the massless Klein-Gordon equation $\Box\Psi=0$ written explicitly in the curved Bronnikov-Ellis background. In the static limit ($\omega = 0$), using Eq.\eqref{BE in proper}, the Klein-Gordon equation reduces to
\begin{eqnarray}
(\ell^2+b_0^2)\psi''(\ell)+2\, \ell \,\psi'(\ell)-L(L+1)\,  \psi(\ell)=0 \label{scalar equation in proper}
\end{eqnarray}
\noindent where we have used $\Psi=\sum_{L=0}^{\infty}\sum_{m=-L}^{L}e^{-i\omega t} \psi(\ell)Y_{Lm}(\theta,\varphi)$ (notation $L$ for multipole order chosen to distinguish it from the proper radial coordinate $\ell$). Due to the spherical symmetry of the background geometry, the azimuthal number $m$ does not appear in the above equation. The above linear  perturbation equation is valid throughout the entire range, i.e.,$-\infty<\ell<\infty$. To analyze the behavior of the solution near the throat and in the two asymptotically flat regions, 
we solve the equation~\eqref{scalar equation in proper} separately on both sides of the throat, i.e., $\ell<0\, \text{and}\,\ell>0$.  We impose appropriate boundary conditions (stated later) to ensure physical consistency of the solution. Introducing the dimensionless variable $x=\frac{\ell^2}{b_0^2}$, the differential equation ~\eqref{scalar equation in proper} becomes,
\begin{eqnarray}
x(1+x)\psi''(x)
+\left(\frac{1}{2}+\frac{3}{2}x\right)\psi'(x)
-\frac{L(L+1)}{4}\psi(x)=0
\label{scalar equation in x}
\end{eqnarray} 
\noindent Eq.~\eqref{scalar equation in x} admits independent analytical solutions in terms of two different hypergeometric functions, which may be used to evaluate the static  TLNs. We have,
\begin{eqnarray}
\psi(x)=C_{2} \sqrt{x}\,\,\,{}_2F_{1}\left(\frac{1}{2}-\frac{L}{2},1+\frac{L}{2};\frac{3}{2};-x\right)
+C_{1}\,\,\,{}_2F_{1}\left(\frac{1}{2}+\frac{L}{2},-\frac{L}{2};\frac{1}{2};-x\right)\label{solution in x}
\end{eqnarray}
\noindent Returning to the proper radial coordinate ($\ell^2=x \, b_0^2$). The solutions on either side of the throat take the form, 
\begin{eqnarray}
\psi_{+}(\ell)
&={}&
A\,\,
{}_2F_{1}\left(
\frac{1}{2}+\frac{L}{2},
-\frac{L}{2};
\frac{1}{2};
-\frac{\ell^{2}}{b_{0}^{2}}
\right)+
B\,\,
\frac{\ell}{b_{0}}\,
{}_2F_{1}\left(
\frac{1}{2}-\frac{L}{2},
1+\frac{L}{2};
\frac{3}{2};
-\frac{\ell^{2}}{b_{0}^{2}}
\right),\nonumber \ell>0
\\[1em]
\psi_{-}(\ell)
&={}&
C\,\,
{}_2F_{1}\left(
\frac{1}{2}+\frac{L}{2},
-\frac{L}{2};
\frac{1}{2};
-\frac{\ell^{2}}{b_{0}^{2}}
\right)
+
D\,\,
\frac{\ell}{b_{0}}\,
{}_2F_{1}\left(
\frac{1}{2}-\frac{L}{2},
1+\frac{L}{2};
\frac{3}{2};
-\frac{\ell^{2}}{b_{0}^{2}}
\right),
 \ell<0
\label{solution in l}
\end{eqnarray}
\noindent The integration constants are fixed by imposing appropriate boundary conditions across the throat, $\ell=0$. In particular, we impose the continuity of the perturbation $\psi(\ell)$ and its radial derivative $\frac{d\psi(\ell)}{d\ell}$ across the wormhole throat. This leads to,
\begin{eqnarray}
\begin{aligned}
\psi_{+}(0) &= \psi_{-}(0)
&&\implies A = C, \\[0.5em]
\left.\frac{d\psi_{+}}{d\ell}\right|_{\ell=0}
&=
\left.\frac{d\psi_{-}}{d\ell}\right|_{\ell=0}
&&\implies B = D
\label{condition I}
\end{aligned}
\end{eqnarray}
Expectedly, since Eq.~\eqref{scalar equation in proper} holds throughout the entire range of the proper radial coordinate ($-\infty<\ell<\infty$), the solution should contain two arbitrary constants.
\noindent Depending on the presence or absence of the external static tidal fields in the two asymptotic regions  (the $\ell<0$ and $\ell>0$ sides of the throat), we may consider the following two scenarios:
\begin{enumerate}
\item The static external tidal field is applied only in the asymptotic region in the $\ell>0$ side of the wormhole, while the $\ell<0$ side, i.e., as $\ell\rightarrow-\infty$, is assumed to be free of it~\cite{strongfieldgravity,chakraborty2026}. This condition yields a relation between $C \,\text{and} \, D$.
\item Alternatively, we may consider the static external tidal fields to be simultaneously present in both asymptotic regions, i.e., as $\ell\rightarrow\infty$ as well as $\ell\rightarrow-\infty$. Due to the symmetry of the metric~\eqref{BE in proper}, we may impose either $B=D=0$ or $A=C=0$. Note that $B=D=0$ and $A=C\neq 0 $ implies a symmetric  perturbation (i.e. $\psi(-\ell)=\psi(\ell)$), while $A=C=0$ and $B=D\neq0$ implies an anti-symmetric perturbation (i.e. $\psi(-\ell)=-\psi(\ell)$).
\end{enumerate}

\noindent Condition 1 above is perhaps the physically relevant one  and is also realisable in practice, if we have a wormhole.
Condition 2 is somewhat mathematical in nature, though it is reminiscent, in a way, of an `entangled' scenario.

\noindent To obtain the scalar Love number from the asymptotic behavior of the perturbation variable $\psi(\ell)$, we first recall the method developed by Thorne~\cite{Thorne} for extracting the multipole moments and tidal fields of any spacetime metric which is asymptotically Cartesian and mass-centered (ACMC). For the scalar perturbation, the asymptotic expansion  
 of the test scalar field $\Psi$, in our notation, reads as,
\begin{eqnarray}
\Psi
=
\sum_{L\geq1}
\Bigg[
\frac{1}{|\ell|^{L+1}}
\left\{
A_L Y_{L0}
+
(L' < L \,\, {\mathrm{pole}})
\right\}
-
|\ell|^L
\left\{
\mathcal{F}_L Y_{L0}
+
(L' < L \,\, {\mathrm{pole}})
\right\}
\Bigg]
\end{eqnarray}
\noindent Here, $A_L$ is the induced scalar multipole moment and $\mathcal{F}_{L}$ denotes the scalar tidal field moments. Scalar Love number is defined as the ratio of the coefficient of the decaying mode, which scales as $|\ell|^{-L-1}$, characterizing the induced scalar response of the wormhole, to the coefficient of the growing mode, which behaves as $|\ell|^{L}$, representing the externally applied tidal field. Following~\cite{chakraborty2026}, we adopt the expression below for the TLNs, written in our notation as:
\begin{eqnarray}
k_{L}^{\text{Scalar}}
&=& \frac{1}{2 b_{0}^{2L+1}}
\left(
\frac{\text{coefficient of }|\ell|^{-L-1}}
{\text{coefficient of } |\ell|^{L}}
\right)
\label{formula_scalar_love}
\end{eqnarray}
\noindent where $b_{0}$  denotes the throat radius. 

\begin{figure}[htbp]
    \centering
    \includegraphics[width=0.9\linewidth]{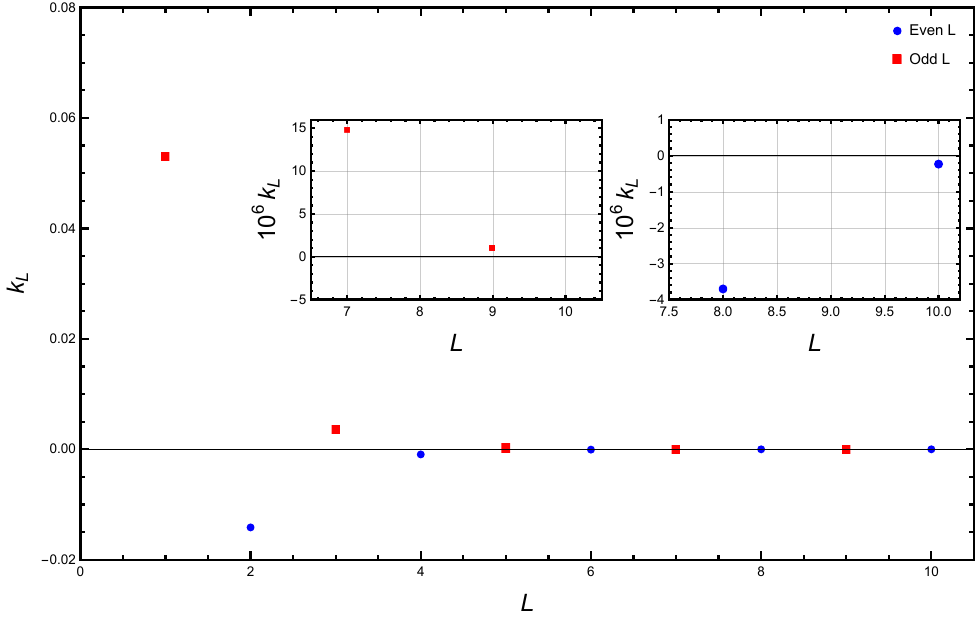}
    \captionsetup{justification=raggedright,singlelinecheck=false}
    \caption{The scalar tidal Love number as a function of the multipole order $L$. The blue and red points correspond to the even and odd multipoles, respectively. The inset shows an enlarged view of the Love numbers for $ L=7,8,9,10$, where their deviation from zero becomes more apparent. }
    \label{fig:scalar_axial_love_number}
\end{figure}

\noindent For the first scenario, we impose the condition that the external static field is present in the asymptotic region $\ell\rightarrow+\infty$ in the $\ell>0$ side of the throat. We expand the $\ell<0$ solution~\eqref{solution in l} in the  asymptotic limit, i.e., as $\ell\rightarrow -\infty$ using asymptotic forms available in \cite{AbramowitzStegun1965}, and obtain
\begin{eqnarray}
\psi_{-\infty}(\ell)&\rightarrow&(-1)^{-1-L}\,\ell^{-1-L}\left(-\frac{
\left(\frac{1}{b_{0}^{2}}\right)^{-L/2}
b_{0}D\sqrt{\pi}\,
\Gamma\!\left(-\frac{1}{2}-L\right)
}{
2\Gamma^{2}\!\left(\frac{1}{2}-\frac{L}{2}\right)
}
+\frac{
\left(\frac{1}{b_{0}^{2}}\right)^{-\frac{1}{2}-\frac{L}{2}}
C\sqrt{\pi}\,
\Gamma\!\left(-\frac{1}{2}-L\right)
}{
\Gamma^{2}\!\left(-\frac{L}{2}\right)
}\right)\nonumber
\\
&+&(-1)^{L}\ell^{L}\left(\frac{
\left(\frac{1}{b_{0}^{2}}\right)^{L/2}
C\sqrt{\pi}\,
\Gamma\!\left(\frac{1}{2}+L\right)
}{
\Gamma^{2}\!\left(\frac{1}{2}+\frac{L}{2}\right)
}
-\frac{
\left(\frac{1}{b_{0}^{2}}\right)^{-\frac{1}{2}+\frac{L}{2}}
D\sqrt{\pi}\,
\Gamma\!\left(\frac{1}{2}+L\right)
}{
2b_{0}\Gamma^{2}\!\left(1+\frac{L}{2}\right)
}\right)
\label{sclar tidal free}
\end{eqnarray}
\noindent To ensure that the externally applied tidal field is zero as $\ell\rightarrow-\infty$, we set the coefficient of the growing mode $\ell^{L}$ to be zero, which leads to,
\begin{eqnarray}
D = 2\,\,C \,\, \frac{\Gamma^{2}\!\left(1+\frac{L}{2}\right)}{\Gamma^{2}\!\left(\frac{1}{2}+\frac{L}{2}\right)}
\label{relation between D and C}
\end{eqnarray}
\noindent Substituting the above value of $D$ (Eq. ~\eqref{relation between D and C} ) in the expression for the positive side
($\ell>0$) in Eq~\eqref{solution in l} and using available asymptotic forms ($\ell\rightarrow\infty$) \cite{AbramowitzStegun1965}, we obtain,
\begin{eqnarray}
\begin{aligned}
\psi_{+\infty}(\ell) \rightarrow{}&
C \ell^{-1-L}\left(\frac{\left(\frac{1}{b_0^2}\right)^{-L/2} b_0  \sqrt{\pi}\,
\Gamma\left(-\frac{1}{2}-L\right)
\Gamma\left(1+\frac{L}{2}\right)^2}
{\Gamma\left(\frac{1}{2}-\frac{L}{2}\right)^2
\Gamma\left(\frac{1}{2}+\frac{L}{2}\right)^2}+
\frac{\left(\frac{1}{b_0^2}\right)^{-\frac{1}{2}-\frac{L}{2}}
\sqrt{\pi}\,
\Gamma\left(-\frac{1}{2}-L\right)}
{\Gamma\left(-\frac{L}{2}\right)^2}\right)
\\
&+
C \ell^{L}\left(\frac{\left(\frac{1}{b_0^2}\right)^{L/2}
\sqrt{\pi}\,
\Gamma\left(\frac{1}{2}+L\right)}
{\Gamma\left(\frac{1}{2}+\frac{L}{2}\right)^2}
+
\frac{\left(\frac{1}{b_0^2}\right)^{-\frac{1}{2}+\frac{L}{2}}
\sqrt{\pi}\,
\Gamma\left(\frac{1}{2}+L\right)}
{b_0\Gamma\left(\frac{1}{2}+\frac{L}{2}\right)^2}\right)
\label{positive asymptotic expansion of variable}
\end{aligned}
\end{eqnarray}
\noindent From Eqs. ~\eqref{formula_scalar_love} and~\eqref{positive asymptotic expansion of variable}, we obtain,
\begin{eqnarray}
k_{L}=
\frac{\Gamma\left(-\frac{1}{2}-L\right)}
{4\Gamma\left(\frac{1}{2}+L\right)}
\left[
\frac{\Gamma\left(1+\frac{L}{2}\right)^2}
{\Gamma\left(\frac{1}{2}-\frac{L}{2}\right)^2}
+
\frac{\Gamma\left(\frac{1+L}{2}\right)^2}
{\Gamma\left(-\frac{L}{2}\right)^2}
\right]
\label{Love number expression}
\end{eqnarray}
\noindent The above expression for the static TLN shows distinct behavior for odd and even multipole orders. Using  the standard property of the Gamma function, i.e.  $\Gamma(-n)$ has a pole for positive values of $n=0,1,2,... $ we find $\frac{1}{\Gamma(-n)}=0$, which implies that the second term in the square bracket in 
~\eqref{Love number expression} vanishes for even values of $L$. Similarly, for odd values of $L$, the first term in the square bracket vanishes. We therefore obtain,
\begin{eqnarray}
\begin{array}{rclcl}
k^{\text{even}}_{L}
&=&
\displaystyle
\frac{\Gamma\left(-\frac{1}{2}-L\right)}
{4\Gamma\left(\frac{1}{2}+L\right)}
\frac{\Gamma\left(1+\frac{L}{2}\right)^2}
{\Gamma\left(\frac{1}{2}-\frac{L}{2}\right)^2}
&=&
\displaystyle
-\frac{2^{2L-1}}{\pi(2L+1)}
\frac{(L!)^4}{[(2L)!]^2}
\\[25pt]
k^{\text{odd}}_{L}
&=&
\displaystyle
\frac{\Gamma\left(-\frac{1}{2}-L\right)}
{4\Gamma\left(\frac{1}{2}+L\right)}
\frac{\Gamma\left(\frac{1+L}{2}\right)^2}
{\Gamma\left(-\frac{L}{2}\right)^2}
&=&
\displaystyle
\frac{2^{2L-1}}{\pi(2L+1)}
\frac{(L!)^4}{[(2L)!]^2}
\end{array}
\label{even-odd Love number expression}
\end{eqnarray}
\noindent In Fig. \ref{fig:scalar_axial_love_number}, we show the scalar Love number ($k_{L}$),  as a function of $L$, where $L$ is an integer varying from $1$ to $10$. Interestingly, we find different behavior for odd and even multipoles as well as a change of sign between successive multipoles. The magnitude of the Love number decreases with increasing multipole order. For example, the Love numbers for $L=1,2,3,4,...$ are $k_{1}= 5.30516\times10^{-2},k_{2}= -1.41471\times10^{-2},k_{3}= 3.63783\times10^{-3}, k_{4}=- 9.23893\times10^{-4}$..., respectively.

\noindent 
\noindent For the second scenario, we first impose the condition $B=D=0$.
Assuming continuity at $\ell =0$, 
we can easily verify that 
\begin{eqnarray}
k_L^{sym} =\frac{
\Gamma\left(-\frac{1}{2}-L\right)
\Gamma^2\left(\frac{1+L}{2}\right)
}{
2\,\Gamma^2\left(-\frac{L}{2}\right)
\Gamma\left(\frac{1}{2}+L\right)
}=
\begin{cases}
0, & L_{\text{even}} = 2,4,6,\ldots, \\[8pt]
\dfrac{2^{2L}(L!)^{4}}{\pi (2L+1)((2L)!)^{2}}
,
& L_{\text{odd}} = 1,3,5,\ldots .
\end{cases}
\label{eq:kL_sym}
\end{eqnarray}
\noindent Similarly, 
when $A=C=0$ and $B=D$, we get 
\begin{eqnarray}
k_L^{anti} =\frac{
\Gamma\left(-\frac{1}{2}-L\right)
\Gamma^2\left(1+\frac{L}{2}\right)
}{
2\,\Gamma^2\left(\frac{1}{2}-\frac{L}{2}\right)
\Gamma\left(\frac{1}{2}+L\right)
}=
\begin{cases}
-\displaystyle
\frac{2^{2L}(L)!^4}
{\pi(2L+1)\left[(2L)!\right]^2},
& L_{\text{even}}=2,4,6\ldots,\\[12pt]
0,
& L_{\text{odd}}=1,3,5,\ldots .
\end{cases}
\label{eq:kL_anti}
\end{eqnarray}
\noindent Note that the coefficients of the growing parts ($\sim \vert\ell\vert^L$), denoted by $F_{\pm}$ in the asymptotic limit $\ell \rightarrow \pm \infty$, have the symmetry $F_-= F_+$ for the symmetric boundary condition and $F_-= -F_+$ for the antisymmetric one. Therefore, 
we may write the coefficient of the decaying term 
when $\ell\rightarrow +\infty$ as,
\begin{equation*}
\text{coefficient of } \vert\ell\vert^{-L-1}
\;=\; \,b_0^{2L+1}\,\left[k_L^{sym}\,\bigl(F_+ + F_-\bigr)+k_L^{anti}\,\bigl(F_+ - F_-\bigr)\right],
\end{equation*}
where $k_L^{sym}$ and $k_L^{anti}$ are the Love numbers for the symmetric and antisymmetric solutions as given in Eqs.~(\ref{eq:kL_sym}) and (\ref{eq:kL_anti}) respectively. For the boundary condition 1, $F_{-}=0$ and we get back the Love numbers as given in Eq.~(\ref{even-odd Love number expression}). Note the relation $k_L=\frac{1}{2}(k_L^ {sym} +k_L^ {anti}) $.

\noindent To sum up, for scalar perturbations, we can easily find analytical expressions for the static TLNs, which reveal their non-zero values. 

{\subsection{Axial  gravitational perturbation}
}
\noindent 
To investigate the axial Love number in Bronnikov-Ellis spacetime, we interpret the minimally coupled phantom scalar field \eqref{eq:action-EH-Phantom} as providing an anisotropic perfect fluid source for the background Bronnikov--Ellis geometry. We then study axial perturbations about this background. 
The background metric $g_{\mu\nu}^{(0)}$ is perturbed by a small-in-magnitude $h_{\mu\nu}$, i.e.,
\begin{eqnarray}
g_{\mu\nu} = g_{\mu\nu}^{\text{(0)}} + h_{\mu\nu},
\qquad
|h_{\mu\nu}| \ll |g_{\mu\nu}|,
\end{eqnarray}
where, in general, the spherically symmetric, static background metric $g_{\mu\nu}^{(0)}$ is given by the line element,
\begin{equation}
    ds^2= -f(r)dt^2 + \frac{dr^2}{g(r)} + r^2 \left(d\theta^2 +\sin^2\theta d\phi^2\right).
\end{equation}
\noindent For the Bronnikov-Ellis spacetime, $f(r)=1$ and $g(r)= 1-\frac{b_0^2}{r^2}$.

\noindent In the  Regge-Wheeler gauge~\cite{Regge}, $h_{\mu\nu}$ can be decomposed into polar and axial sectors. For axial perturbations, we have
\begin{eqnarray}
h_{\mu\nu}^{Lm\,\text{(axial)}}
=\begin{pmatrix}
0 & 0 &
\scriptstyle -h_0^{Lm}(r)\csc\theta\,\partial_\phi Y_{Lm} &
\scriptstyle h_0^{Lm}(r)\sin\theta\,\partial_\theta Y_{Lm}
\\[3pt]
0 & 0 &
\scriptstyle -h_1^{Lm}(r)\csc\theta\,\partial_\phi Y_{Lm} &
\scriptstyle h_1^{Lm}(r)\sin\theta\,\partial_\theta Y_{Lm}
\\[3pt]
\scriptstyle -h_0^{Lm}(r)\csc\theta\,\partial_\phi Y_{Lm} &
\scriptstyle -h_1^{Lm}(r)\csc\theta\,\partial_\phi Y_{Lm} &
0 & 0
\\[3pt]
\scriptstyle h_0^{Lm}(r)\sin\theta\,\partial_\theta Y_{Lm} &
\scriptstyle h_1^{Lm}(r)\sin\theta\,\partial_\theta Y_{Lm} &
0 & 0
\end{pmatrix}
\label{axial_h}
\end{eqnarray}
\noindent where $ Y_{L m}(\theta,\phi)$ are the scalar spherical harmonics. Therefore, axial perturbations contain the two unknown radial functions: $h_{0}^{Lm}(r) \,\text{and}\, h_{1}^{Lm}(r)$.
\noindent In the linear regime of the perturbations, the two unknown variables $h_{0}(r)\, \text{and}\, h_{1}(r)$ are determined by the perturbed Einstein equations,
\begin{eqnarray}
    \delta G_{\mu\nu}= 8\pi \,\delta T_{\mu\nu}.
\end{eqnarray}
\noindent We consider matter sources which support the background geometries as described by an anisotropic perfect fluid with a stress-energy tensor which can be written as,
\begin{eqnarray}
    T_{\mu\nu}= \rho u_{\mu}u_{\nu}+(p_{r}-p_{t})v_{\mu}v_{\nu}+p_{t}(g_{\mu\nu}+u_{\mu}u_{\nu}),
\label{fluid_SET}
\end{eqnarray}
\noindent where,  $u^{\mu}$ denotes the fluid four-velocity and $v^{\mu}$ is a unit spacelike vector in the radial direction, which is orthogonal to $u^{\mu}$. Also $\rho$ is the energy density, $p_{r}$ is the radial pressure, and $p_t$ stands for the tangential pressure along the transverse direction. In an orthonormal basis, using the background metric~\eqref{BE in radial}, we have $v^{\mu}=\left(\sqrt{1-\frac{b_0^2}{r^2}}\right)\delta^{\mu}_{r}$ and $u_{\mu}=-\delta^{t}_{\mu}$. Perturbation of the scalar quantities such that  $(\delta \rho,\delta p_r,\delta p_t)$ do not contribute to the axial sector. In contrast, perturbations of vector quantities, such as the fluid four-velocity perturbation $\delta u^{\mu}$ and perturbation $\delta v^{\mu}$ of the spacelike vector $v^{\mu}$,  do contribute. As the background metric is spherically symmetric and static, we can decompose the perturbed vectors into vector spherical harmonics \cite{Kojima,Chakraborty2025}, which read as,
\begin{eqnarray}
\begin{array}{rclcl}
\delta u^{\theta}_{\mathrm{axial}}
&=&
\displaystyle
-\sum_{L,m}
\frac{\sqrt{f(r)}\,U^{up}(r)e^{-i\omega t}}
{4\pi(p_t+\rho)r^2}
\frac{\partial_{\phi}Y_{L m}}{\sin\theta},
&&
\displaystyle
\delta u^{\phi}_{\mathrm{axial}}
=
\sum_{L,m}
\frac{\sqrt{f(r)}\,U^{up}(r)e^{-i\omega t}}
{4\pi(p_t+\rho)r^2}
\frac{\partial_{\theta}Y_{L m}}{\sin\theta},
\\[8pt]
\delta v^{\theta}_{\mathrm{axial}},
&=&
\displaystyle
-\sum_{L,m}
\frac{\sqrt{g(r)}\,V^{up}(r)e^{-i\omega t}}
{4\pi(p_t+\rho)r^2}
\frac{\partial_{\phi}Y_{L m}}{\sin\theta}
&&
\displaystyle
\delta v^{\phi}_{\mathrm{axial}}
=
\sum_{L,m}
\frac{\sqrt{g(r)}\,V^{up}(r)e^{-i\omega t}}
{4\pi(p_t+\rho)r^2}
\frac{\partial_{\theta}Y_{L m}}{\sin\theta},
\end{array}
\label{fluid_perturbation}
\end{eqnarray}
\noindent where, $\rho$ and $p_{t}$ are the unperturbed energy density, tangential pressure, and $ U^{up}(r) \,\text{and} \,V^{up}(r) $ are the two unknown functions to be determined. In the static case $\omega=0$, the perturbation variable $h_1(r)$ vanishes identically  \cite{Biswas,Chakraborty2025,Pani2018,chakraborty2026} and if we consider $\delta u^{\mu}_{\text{axial}}=\delta v^{\mu}_{\text{axial}}=0,\,  \text{which implies} \,\, U^{up}(r)=V^{up}(r)=0$, the other perturbation variable $h_{0}$ satisfies the following master equation, which is referred as the equation in the `up' convention \cite{Biswas,Chakraborty2025,Pani2018,chakraborty2026},
\vspace{0.1in}
\begin{eqnarray}
g(r) \frac{d^{2}h_{0}}{dr^2}
-4\pi r(p_r+\rho)\frac{dh_{0}}{dr}
-\left[
\frac{(L+2)(L-1)}{r^2}
+\frac{2g}{r^2}
+8\pi(\rho-p_r+2p_t)
\right]h_0= 0,
\text{(up)}
\label{up_master_eqaution}
\end{eqnarray}

\noindent  On the other hand, if we set $\delta u_{\mu}^{\text{axial}}=\delta v_{\mu}^{\text{axial}}=0$,  we obtain \,\, $U^{up}(r)=-4\pi (\rho+p_{t})f^{-1}h_0,\,\,V^{up}(r)=-4\pi (\rho+p_{t})h_1$. This choice is referred to as the `down' convention, 
for which the perturbation variable $h_{0}$ satisfies a slightly different differential equation given as \cite{Chakraborty2025,chakraborty2026},
\vspace{0.1in}
\begin{eqnarray}
g(r) \frac{d^{2}h_{0}}{dr^2}
-4\pi r(p_r+\rho)\frac{dh_{0}}{dr}
-\left[
\frac{(L+2)(L-1)}{r^2}
+\frac{2g}{r^2}
-8\pi(\rho+p_r)
\right]h_0 &= 0 .
\quad \text{(down)}
\label{down_master-equation}
\end{eqnarray}

\noindent We solve these two master equations by considering the background geometry (Bronnikov-Ellis wormhole) sourced by the anisotropic perfect fluid.
\noindent 
To calculate the unperturbed energy and pressure densities of such an anisotropic perfect fluid, we use the Einstein field equation $G^{\mu}_{\nu}=8\pi T^{\mu}_{\nu}$, where  $T^{\mu}_{\nu}=\text{diag}(-\rho,p_{r},\,p_{t},\,p_{t})$. Using the background metric~\eqref{BE in radial}, recall that the components of the corresponding energy -momentum tensor are found to be,
\begin{eqnarray}
\rho=-\frac{b_{0}^{2}}{8\pi r^4}=p_{r} ,\quad \quad p_{t}=\frac{b_{0}^{2}}{8\pi r^4} .
\label{stress-energy-tensor-r}
\end{eqnarray}
\noindent Substituting the unperturbed energy and pressure densities ~\eqref{stress-energy-tensor-r}  into equations ~\eqref{up_master_eqaution},~\eqref{down_master-equation}, we find that both equations reduce to the following common form \footnote{In general, the conditions \(\delta u^\mu=0\) and \(\delta u_\mu=0\) ( $
\delta u^{\mu}=0$ does not mean $\delta u_{\mu}=0$) are not equivalent. However, since for this BE wormhole background, $\rho+p_{t}=0$, which forces both $U^{up} \,and\,V^{up}$ to vanish. Consequently, the resulting perturbation equations reduce to the same equation.}:
\begin{eqnarray}
\left(r^{3}-b_{0}^{2}r\right)\frac{d^{2}h_0}{dr^{2}}
+b_{0}^{2}\frac{d h_0}{dr}
-\left[(L+2)(L-1)+2\right]r\,h_0=0 .
\label{axial_r}
\end{eqnarray}
\noindent Since our work involves the proper radial coordinate $\ell$, Eq.~\eqref{axial_r} is re-expressed in terms of $ \ell$ (where $ r=\sqrt{\ell^2+b_0^2}$) as,
\begin{eqnarray}
(\ell^2+b_0^2)\frac{d^2 h_0}{d\ell^2}-L(L+1)h_0=0 .
\label{axial_p}
\end{eqnarray}
\noindent We employ the same dimensionless variable $x=\frac{\ell^2}{b_0^2}$, as introduced in the scalar perturbation case. Eq.~\eqref{axial_p} reduces to,
\begin{eqnarray}
x(1+x)h_{0}''(x)
+\left(\frac{1}{2}+\frac{1}{2}x\right)h_{0}'(x)
-\frac{L(L+1)}{4}h_{0}=0.
\label{axial_x}
\end{eqnarray}
\noindent This equation admits analytical solutions in terms of hypergeometric functions. We have,
\begin{eqnarray}
h_{0}
=
C_{1}\,\,{}_2F_{1}\!\left(
-\frac{1}{2}-\frac{L}{2},
\frac{L}{2};
\frac{1}{2};
-x
\right)
+
C_{2}\,\sqrt{x}\,\,{}_2F_{1}\!\left(
\frac{1}{2}+\frac{L}{2},
-\frac{L}{2};
\frac{3}{2};
-x
\right),
\label{axial_solh0}
\end{eqnarray}
where $C_{1}$ and $C_2$ are integration constants.
\noindent In terms of the proper radial coordinate $\ell$, the Eq~\eqref{axial_solh0} can be expressed as
\begin{eqnarray}
\begin{array}{rcl}
h_{0}^{+}(\ell)
&=&
\displaystyle
E\,{}_2F_{1}\!\left(
-\frac{1}{2}-\frac{L}{2},
\frac{L}{2};
\frac{1}{2};
-\frac{\ell^2}{b_0^2}
\right)
+
F\left(\frac{\ell}{b_0}\right)
{}_2F_{1}\!\left(
\frac{1}{2}+\frac{L}{2},
-\frac{L}{2};
\frac{3}{2};
-\frac{\ell^2}{b_0^2}
\right)
\quad \ell>0 ,
\\[1em]
h_{0}^{-}(\ell)
&=&
\displaystyle
G\,{}_2F_{1}\!\left(
-\frac{1}{2}-\frac{L}{2},
\frac{L}{2};
\frac{1}{2};
-\frac{\ell^2}{b_0^2}
\right)
+
H\left(\frac{\ell}{b_0}\right)
{}_2F_{1}\!\left(
\frac{1}{2}+\frac{L}{2},
-\frac{L}{2};
\frac{3}{2};
-\frac{\ell^2}{b_0^2}
\right)
\quad \ell<0 ,
\end{array}
\label{eq135}
\end{eqnarray}
where  $E$, $F$, $G$, and $H$ are arbitrary constants to be determined using appropriate boundary conditions. 
\noindent We now proceed in the same manner as done before for scalar perturbations. Requiring $h_{0} \,\text{and} \,\frac{d h_{0}}{d\ell}$ to remain continuous across the throat $\ell=0$,  and ensuring that no external tidal fields exist in the asymptotic region on the other side of the throat (i.e.  $\ell<0$), 
 the four arbitrary constants are fixed as follows,
\begin{eqnarray}
\begin{array}{rcl}
E &=& G,\qquad F = H,
\\[8pt]
H &=&
G\,\mathlarger{\frac{
2\,\Gamma\left(\frac{1+L}{2}\right)
\Gamma\left(\frac{3+L}{2}\right)
}{
\Gamma\left(1+\frac{L}{2}\right)
\Gamma\left(\frac{L}{2}\right)
}}.
\end{array}
\label{eq136}
\end{eqnarray}
Finally, taking the asymptotic limit on the $\ell>0$ side of the throat  in Eq.~\eqref{eq135} and using the above constraints (as in \eqref{eq136})  on the integration constants we obtain the following form:
\begin{eqnarray}
\begin{array}{rcl}
h_0^{+\infty}(\ell)
&\rightarrow&
\displaystyle
\ell^{-L}E
\left[
b_0^{L}\sqrt{\pi}\,
\frac{
\Gamma\left(-\frac{1}{2}-L\right)
}{
\Gamma\left(-\frac{1}{2}-\frac{L}{2}\right)
\Gamma\left(\frac{1}{2}-\frac{L}{2}\right)
}
+
b_0^{L}\sqrt{\pi}\,
\frac{
\Gamma\left(-\frac{1}{2}-L\right)
\Gamma\left(\frac{1}{2}+\frac{L}{2}\right)
\Gamma\left(\frac{3}{2}+\frac{L}{2}\right)
}{
\Gamma\left(1-\frac{L}{2}\right)
\Gamma\left(1+\frac{L}{2}\right)
\Gamma\left(-\frac{L}{2}\right)
\Gamma\left(\frac{L}{2}\right)
}
\right]
\\[8pt]
&&\displaystyle
+\ell^{L+1}E
\left[
\frac{b_0^{1-L}L(1+L)\sqrt{\pi}}{\ell^2}
\frac{
\Gamma\left(\frac{1}{2}+L\right)
}{
(2L-1)
\Gamma\left(1+\frac{L}{2}\right)
\Gamma\left(\frac{L}{2}\right)
}
\right.
\\[8pt]
&&\displaystyle\left.
\qquad\qquad
+
2b_0^{-1-L}\sqrt{\pi}
\frac{
\Gamma\left(\frac{1}{2}+L\right)
}{
\Gamma\left(1+\frac{L}{2}\right)
\Gamma\left(\frac{L}{2}\right)
}
\right].
\end{array}
\label{axial_h_0}
\end{eqnarray}
\noindent From the above Eq.~\eqref{axial_h_0}, it is evident that, at large distances, we have the coefficient of the growing modes from terms which
vary as $\ell^{(L+1)}$ and the coefficient of the decaying mode from terms
which vary as $ \ell^ {-L} $. To relate with the static Love number, we recall that for axial perturbations, in our notation, the asymptotic expansion 
of the metric component $g_{t\phi}$ can be written as (following ~\cite{Thorne}),
\begin{eqnarray}
g_{t\phi}
=
\frac{2J}{|\ell|}\sin^2\theta
+\sin\theta
\sum_{L\geq2}
\Bigg[
\frac{2}{|\ell|^L}
\left(
\sqrt{\frac{4\pi}{2L+1}}\,
\frac{S_L}{L}\,
\partial_\theta Y_{L0}
+ 
(L' < L \,\, {\mathrm{pole}})
\right)
+ \nonumber \\
2|\ell|^{L+1}\left (
\frac{1}{3L(L-1)}
\mathcal{B}_L\,\partial_\theta Y_{L0}
+
(L' < L \,\, {\mathrm{pole}})\right )
\Bigg],
\label{gtphi}
\end{eqnarray}
\noindent where $J$ represents the angular momentum of the spacetime. Here, $J=0$ for the non-rotating static Bronnikov-Ellis wormhole. $S_{L}$ are the induced spin multipole moments, and $\mathcal{B}_{L}$ denote magnetic tidal field moments. The dimensionless magnetic Love number is then defined as the ratio between the coefficient of the dominant decaying part, scaling as $|\ell|^{-L}$, to the dominant growing part, which scales as $|\ell|^{L+1}$, with an appropriate normalization factor. In our notation, the corresponding Love number is defined as~\cite{chakraborty2026},
\begin{eqnarray}
k_{L}^{\text{magnetic}}
&=& -\left(
\frac{L}{2(L+1)b_{0}^{2L+1}}
\right)
\left(
\frac{\text{coefficient of } |\ell|^{-L}}
{\text{coefficient of } |\ell|^{L+1}}
\right).
\label{formula_love_magnetic}
\end{eqnarray}
\noindent Using ~\eqref{axial_h_0}, ~\eqref{gtphi} and~\eqref{formula_love_magnetic}, we obtain
\begin{eqnarray}
k_{L}=
\frac{L\,
\Gamma\left(-\frac{1}{2}-L\right)
\left[-
\frac{
\Gamma\left(1+\frac{L}{2}\right)
\Gamma\left(\frac{L}{2}\right)
}{
\Gamma\left(-\frac{1}{2}-\frac{L}{2}\right)
\Gamma\left(\frac{1}{2}-\frac{L}{2}\right)
}
-
\frac{
\Gamma\left(\frac{1+L}{2}\right)
\Gamma\left(\frac{3+L}{2}\right)
}{
\Gamma\left(1-\frac{L}{2}\right)
\Gamma\left(-\frac{L}{2}\right)
}
\right]
}{
4(1+L)\,
\Gamma\left(\frac{1}{2}+L\right)
}
\label{eq38}
\end{eqnarray}
Here too we have different behavior for odd and even $L$. Specifically, we find,
\begin{eqnarray}
\begin{array}{rclcl}
k^{\text{even}}_{L}
&=&
\displaystyle
-\frac{L\,\Gamma\left(-\frac{1}{2}-L\right)}
{4(1+L)\,\Gamma\left(\frac{1}{2}+L\right)}
\frac{
\Gamma\left(1+\frac{L}{2}\right)
\Gamma\left(\frac{L}{2}\right)
}{
\Gamma\left(-\frac{1}{2}-\frac{L}{2}\right)
\Gamma\left(\frac{1}{2}-\frac{L}{2}\right)
}
&=&
\displaystyle
-\frac{2^{2L-1}}{\pi(2L+1)}
\frac{(L!)^4}{[(2L)!]^2}
\\[10pt]
k^{\text{odd}}_{L}
&=&
\displaystyle
-\frac{L\,\Gamma\left(-\frac{1}{2}-L\right)}
{4(1+L)\,\Gamma\left(\frac{1}{2}+L\right)}
\frac{
\Gamma\left(\frac{1+L}{2}\right)
\Gamma\left(\frac{3+L}{2}\right)
}{
\Gamma\left(1-\frac{L}{2}\right)
\Gamma\left(-\frac{L}{2}\right)
}
&=&
\displaystyle
\frac{2^{2L-1}}{\pi(2L+1)}
\frac{(L!)^4}{[(2L)!]^2}
\end{array}
\label{eq39a}
\end{eqnarray}

\begin{figure}[htbp]
    \centering
    \includegraphics[width=0.9\linewidth]{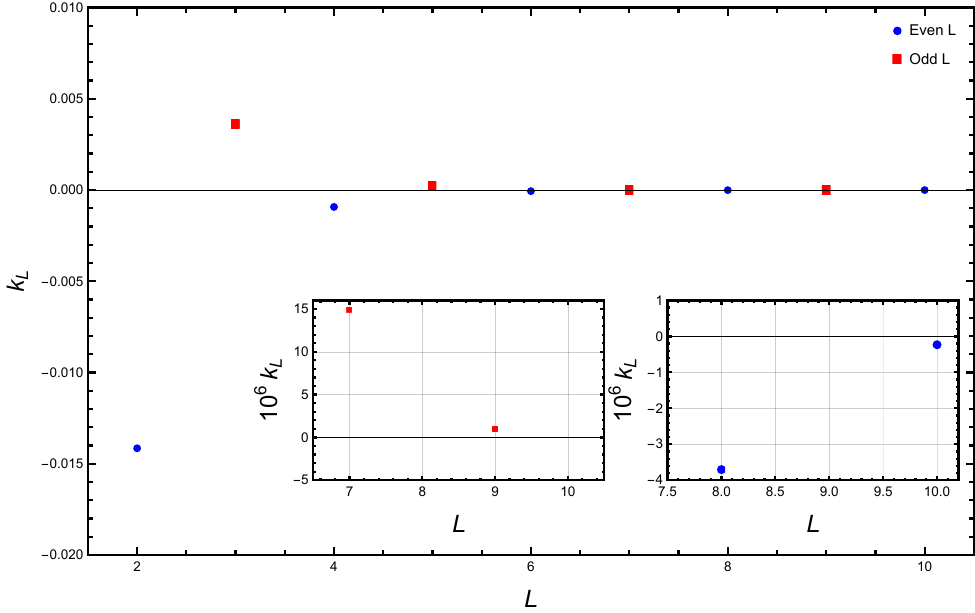}
    \captionsetup{justification=raggedright,singlelinecheck=false}
    \caption{The axial tidal Love number as a function of the multipole order $L$. The blue and red points correspond to the even and odd multipoles. The inset shows an enlarged view of the Love numbers for $ L=7,8,9,10$, where their deviation from zero becomes more apparent. }
    \label{fig:axial_love_number}
\end{figure}
\noindent 
Numerical values for axial Love numbers as  obtained in Eq.~\eqref{eq39a} are shown graphically for different $L$ values in  Figure~\ref{fig:axial_love_number}.

\noindent For the other boundary conditions, i.e. with $F=H=0$ 
,
we find
\begin{eqnarray}
\begin{array}{rcl}
k_L^{symm}
&=&
\displaystyle
-\frac{
L\,\Gamma\left(-\frac{1}{2}-L\right)
\Gamma\left(1+\frac{L}{2}\right)
\Gamma\left(\frac{L}{2}\right)
}{
2(1+L)\,
\Gamma\left(-\frac{1}{2}-\frac{L}{2}\right)
\Gamma\left(\frac{1}{2}-\frac{L}{2}\right)
\Gamma\left(\frac{1}{2}+L\right)
}
\\[10pt]
&&\displaystyle
=
\begin{cases}
\displaystyle
-\frac{2^{2L}(L!)^4}
{\pi(2L+1)[(2L)!]^2},
& L_{\mathrm{even}}=2,4,6,\ldots,
\\[8pt]
0,
& L_{\mathrm{odd}}=3,5,\ldots .
\end{cases}
\end{array}
\label{F and H=0,l>0}
\end{eqnarray}
\noindent Similarly (as done earlier for the scalar case), when $E=G=0$ 
, we have
\begin{eqnarray}
\begin{array}{rcl}
k_L^{anti} 
& = &
\displaystyle
-\frac{
L\,\Gamma\left(-\frac{1}{2}-L\right)
\Gamma\left(\frac{1+L}{2}\right)
\Gamma\left(\frac{3+L}{2}\right)
}{
2(1+L)\,
\Gamma\left(1-\frac{L}{2}\right)
\Gamma\left(-\frac{L}{2}\right)
\Gamma\left(\frac{1}{2}+L\right)
}\\[10pt]
&&\displaystyle
=
\begin{cases}
\displaystyle
0, & L_{\text{even}} = 2,4,6,\ldots,\\[8pt]
\displaystyle
\frac{2^{2L}(L!)^4}
{\pi(2L+1)[(2L)!]^2}
,
& L_{\text{odd}} = 3,5,\ldots .
\end{cases}
\end{array}
\end{eqnarray}
\noindent  We can see that the scalar and axial Love numbers are identical. The reason may be understood as follows. We can reproduce the scalar equation
\eqref{scalar equation in proper} from axial gravitational perturbation equation \eqref{axial_p} by the transformation
\begin{eqnarray}
    h_{0}=(\ell^2 +b_{0}^2)\frac{d\psi}{d\ell}
    \label{h_0 to psi}
\end{eqnarray} 
\noindent Furthermore, the asymptotic ($\ell\rightarrow\infty \,\text{and}\, \ell\rightarrow -\infty$) behavior of the test scalar field $\psi$ in the scalar perturbation case can be written as,
\begin{eqnarray}
\psi\sim P|\ell|^L+Q|\ell|^{-L-1}\end{eqnarray}
\noindent where P and Q are some arbitrary constants. From equation \eqref{h_0 to psi}, in the  asymptotic limit ($\ell\rightarrow\infty \,\text{and}\, \ell\rightarrow -\infty$), retaining only the  leading-order contribution, equation~\eqref{h_0 to psi} reduces to
\begin{eqnarray}
h_0\sim LP|\ell|^{L+1}-(L+1)Q|\ell|^{-L}.
\end{eqnarray}
Using the respective definitions of the scalar~\eqref{formula_scalar_love} and axial~\eqref{formula_love_magnetic} Love numbers, this transformation directly yields 
\begin{eqnarray}
k_L^{\mathrm{axial}}=k_L^{\mathrm{scalar}}
\end{eqnarray}
\noindent Therefore, as found for the scalar perturbations, the axial Love numbers
(magnetic) may also be non-zero and indicate that tidal effects could cause deformations.
\vspace{0.2cm}

{\section{Love numbers for the zero mass braneworld black hole}}

\noindent We now turn our attention to another spherically symmetric, static spacetime and investigate its static tidal response and the corresponding Love numbers. Consider the following one parameter line element,
\begin{eqnarray} 
ds^{2} = -\left(1-\frac{b_{0}^2}{r^2}\right)dt^{2} +\frac{dr^{2}}{1-\frac{b_{0}^2}{r^2}} +r^{2} \left( d\theta^{2} +\sin^{2}\theta\,d\phi^{2} \right)\label{RN with imagniary charge} \end{eqnarray}
which represents a singular black hole (horizon at $r=b_0$). 

\noindent The above line element can be sourced in two ways, theoretically. The first of them involves braneworld gravity.
It is known \cite{Maartens2010} that the effective Einstein equations
on the 3-brane immersed in a five dimensional bulk is given as:
\begin{eqnarray}
G_{\mu\nu} = -\Lambda g_{\mu\nu}-{\cal E}_{\mu\nu} + \kappa T_{\mu\nu} + 6 \frac{\kappa}{\lambda}
S_{\mu\nu}
\end{eqnarray}
where $\Lambda$ is a four dimensional cosmological constant on the 3-brane, $T_{\mu\nu}$ is stress--energy of on-brane
matter and $S_{\mu\nu}$ is the so-called quadratic stress energy on the brane. The traceless ${\cal E}_{\mu\nu}$ is a purely
geometric, which partly depends on  the extra dimension and is related to the Weyl tensor of the
bulk five-dimensional spacetime.
Interestingly, it is possible to circumvent energy-condition violations through the
purely geometric ${\cal E}_{\mu\nu}$ (which depends on the bulk Weyl tensor)
and additional on-brane matter. One may include the energy-condition violating parts of the effective matter in the traceless 
${\cal E}_{\mu\nu}$ (since it is purely geometric and has no
constraint on its positivity) and the rest can be adjusted in the additional terms involving on-brane matter.
This was shown earlier for
the regularised geometry discussed in \cite{Kar2024} and will work for
our case here too. Note that in braneworld literature, the
term  $\frac{-b_0^2}{r^2}$ in the braneworld black hole line element is referred to as  a `tidal charge term' and $b_0^2$ is the `tidal charge
parameter'.  
\cite{DADHICH20001}.  

\noindent The second way of constructing a source for the geometry
uses a total action given by,
\begin{eqnarray}
S = S_{EH} + S_{\text{source}}
= \int \frac{\sqrt{-g}\, R\,}{16\pi}\, d^4x
-\int \sqrt{-g}\,\mathcal{L(\textbf{F})}\, d^4x
\end{eqnarray}
\noindent Here, $\textbf{F}=F_{\mu\nu}F^{\mu\nu}$, where $F_{\mu\nu}$ is the electromagnetic field strength tensor. The Lagrangian density associated with magnetic charge $q_{m}$ is defined as $\mathcal{L}(\textbf{F})=-\gamma\mathbf{F}$ and $\gamma=\frac{b_0^2}{16\, \pi \,q^2_{m}}$~. From this linear magnetic Lagrangian density, a stress-energy tensor violating the energy condition(NEC, WEC) is generated ~\cite{Kar2024}. In the  orthonormal, non-coordinate (frame) basis, the stress energy tensor is obtained from the Einstein field equations, $G_{ab} =8\pi T_{ab}$. Assuming {$T^a{}_{b}=\text{diag}(-\rho(\ell),p_r(\ell),p_t(\ell),p_t(\ell))$}, we have,
\begin{eqnarray}
\rho=-\frac{1}{8\pi}\frac{b_{0}^{2}}{r^4}=p_{t} ,\quad \quad p_{r}=\frac{1}{8\pi}\frac{b_{0}^{2}}{r^4}
\label{eq=138}
\end{eqnarray}
\noindent Thus, the electromagnetic field generated by the magnetic charge violates the energy conditions throughout the entire range of $r$, i.e., $b_0\leq r\leq\infty$, as in the previously studied Bronnikov-Ellis wormhole, where also the energy condition is violated by the phantom scalar field. 

\vspace{0.2cm}
\noindent In the next two subsections, we analyze the scalar and axial perturbations for the above geometry and calculate the corresponding Love numbers, by imposing the appropriate boundary condition at the horizon $r=b_0$.

\vspace{0.27cm}

{\centering\subsection{Scalar Perturbation}}

\noindent Similar to scalar perturbations in wormholes,  here we consider a free, minimally coupled test scalar field on this background spacetime~\eqref{RN with imagniary charge}. The Klein-Gordon equation after the
usual separation of variables, yields the following radial equation,
\begin{eqnarray}
    (r^2-b_0^2)\frac{d^2 \psi}{dr^2}+2 r\frac{d\psi}{dr}-L(L+1)\psi=0\label{eq=139}
\end{eqnarray}
\noindent To convert this into a standard Legendre equation, we introduce the dimensionless variable $x=\frac{r}{b_0}$ and rewrite ~\eqref{eq=139} as,
\begin{eqnarray}
(1-x^2)\frac{d^2 \psi}{dx^2}-2 x \frac{d\psi}{d x}+L(L+1)\psi(x)=0
\end{eqnarray}
The general solution for $\psi$ is written in terms of Legendre functions $P_L(x)$,
$Q_L(x)$ (as defined in the domain $x\geq 1$ \cite{AbramowitzStegun1965})\footnote{\url{https://dlmf.nist.gov/}}.\,
\begin{eqnarray}
\psi(x) = C_1 \,\,P_L\left(x\right)
+ C_2 \,\, Q_L\left(x\right)\label{eq=145},
\end{eqnarray}
where $P_L(x)$ is the usual Legendre polynomial defined in the domain $x>1$ and 
\begin{equation}
Q_{L}(x)
=
\frac{1}{2}P_{L}(x)
\ln\left(\frac{x+1}{x-1}\right)
-
\sum_{k=1}^{L}
\frac{1}{k}
P_{k-1}(x)P_{L-k}(x),
\qquad x>1.
\end{equation}
\noindent 
In the asymptotic region, $P_L\left(\frac{r}{b_0}\right) \rightarrow r^{L}$ and $ Q_L\left(\frac{r}{b_0}\right) \rightarrow r^{-1-L} $. For the regularity at the horizon $r=b_0$, requires the coefficient of the $ Q_L\left(\frac{r}{b_0}\right)$ solution to vanish, since it diverges at the horizon \cite{AbramowitzStegun1965}, which implies $C_2=0$. Hence, the solution ~\eqref{eq=145} has no decaying mode. This shows that the static scalar tidal Love number is zero for all multipole orders $L$.

\

{\centering\subsection{Axial gravitational Perturbation}}

\noindent For the axial perturbation case, we consider the source of the unperturbed spacetime
as an anisotropic perfect fluid. The energy-momentum tensor is given by $T^{\mu}_{\nu}=\text{diag}(-\rho,p_{r},p_{t},p_{t})$, where
\begin{eqnarray}
\rho=-\frac{1}{8\pi}\frac{b_{0}^{2}}{r^4}=p_{t} ,\quad \quad p_{r}=\frac{1}{8\pi}\frac{b_{0}^{2}}{r^4}
\label{eq=46}
\end{eqnarray}
In the static limit, from the equations ~\eqref{up_master_eqaution}, ~\eqref{down_master-equation}, the perturbation variable $h_0$ 
is found to satisfy following differential equations,
\begin{eqnarray}
\left(r^4-r^2 b_0^2\right)h_0''(r)
-\left[L(L+1)r^2-6b_0^2\right]h_0(r)
&=0\quad \qquad (\text{up})\nonumber\\
\left(r^4-r^2 b_0^2\right)h_0''(r)
-\left[L(L+1)r^2-2b_0^2\right]h_0(r)
&=0 \quad\qquad (\text{down})
\label{eq=47}
\end{eqnarray}
\noindent To solve the above equations, we use a change of variable from the radial coordinate $r$ to a dimensionless variable $x=\frac{b_0^2}{r^2}$. The equations for $h_{0}$ reduce to,
\begin{eqnarray}
x(1-x) \frac{d^2 h_0}{d x^2}+\left(\frac{3}{2}-\frac{3}{2}x\right)\frac{d h_0}{dx}-\left( \frac{L(L+1)}{4 x}-\frac{3}{2}\right)h_0 &=0\qquad\qquad (\text{up})\\
x(1-x) \frac{d^2 h_0}{d x^2}+\left(\frac{3}{2}-\frac{3}{2}x\right)\frac{d h_0}{dx}-\left( \frac{L(L+1)}{4 x}-\frac{1}{2}\right)h_0 &=0\qquad\qquad (\text{down})
\label{eq=48}
\end{eqnarray}
\noindent We now recast the perturbation equations into hypergeometric form 
via the transformation $h_0(x)=x^{L/2} F(x)$. 
This yields the forms
\begin{eqnarray}
\begin{array}{rclcl}
x(1-x)\frac{d^2F}{dx^2}
+\left(L+\frac{3}{2}-x\left(L+\frac{3}{2}\right)\right)\frac{dF}{dx}
+\left(\frac{3}{2}-\frac{L(L+1)}{4}\right)F
&=&
0
&&\quad \text{(up)}
\\[8pt]
x(1-x)\frac{d^2F}{dx^2}
+\left(L+\frac{3}{2}-x\left(L+\frac{3}{2}\right)\right)\frac{dF}{dx}
+\left(\frac{1}{2}-\frac{L(L+1)}{4}\right)F
&=&
0
&&\quad \text{(down)}.
\end{array}
\label{eq=155}
\end{eqnarray}
\noindent The solution of the equations in ~\eqref{eq=155} are given by
\begin{eqnarray}
F(x)^{(\text{up})}=
C_2\,x^{-L-\frac{1}{2}}\,\,
{}_2F_1\left(
-\frac{3}{2}-\frac{L}{2},
1-\frac{L}{2};
\frac{1}{2}-L;
x
\right)
+\nonumber\\
C_1\,\,{}_2F_1\left(
-1+\frac{L}{2},
\frac{3}{2}+\frac{L}{2};
\frac{3}{2}+L;
x
\right) \nonumber\\[6pt]
F(x)^{(\text{down})}=
C_3\,x^{-L-\frac{1}{2}}\,\,
{}_2F_1\left(-1-\frac{L}{2},\frac{1-L}{2};
\frac{1}{2}-L;
x
\right)
+\nonumber\\
C_4\,\,{}_2F_1\left(
\frac{L-1}{2},
1+\frac{L}{2};
\frac{3}{2}+L;
x
\right)
\label{eq50}
\end{eqnarray}
\noindent Returning to the radial coordinate $r$, the final solution can be written as
\begin{eqnarray}
h_0^{(up)} = C_2 \,\left(\frac{r}{b_0}\right)^{(1+L)}\,{}_2F_1\left(
-\frac{3}{2}-\frac{L}{2},
1-\frac{L}{2};
\frac{1}{2}-L;
\frac{b_0^2}{r^2}
\right) + \nonumber \\ C_1 \left(\frac{r}{b_0}\right)^{-L}
\,\,{}_2F_1\left(
-1+\frac{L}{2},
\frac{3}{2}+\frac{L}{2};
\frac{3}{2}+L;
\frac{b_0^2}{r^2}
\right)\nonumber \\
h_0^{\text{(down)}} = C_3 \,\left(\frac{r}{b_0}\right)^{(1+L)}\,{}_2F_1\left(-1-\frac{L}{2},
\frac{1-L}{2};
\frac{1}{2}-L;
\frac{b_0^2}{r^2}
\right)+ \nonumber \\ C_4 \left(\frac{r}{b_0}\right)^{-L}
\,\,{}_2F_1\left(\frac{L-1}{2},
1+\frac{L}{2};
\frac{3}{2}+L;
\frac{b_0^2}{r^2}
\right)
\label{eq=151}
\end{eqnarray}
\noindent For the `up' convention, the first order derivative of the  Hypergeometric function 
associated with $r^{-L}$ is divergent at the horizon $r=b_0$ except for the quadrupole mode $L=2$. Therefore, regularity at the horizon requires $C_1=0$, which eliminates the decaying $r^{-L}$ mode for all $L\neq 2$. This implies the static axial Love number is zero for all $L\neq 2$. For the $L=2$ case, the above solution ~\eqref{eq=151} is regular at the horizon $r=b_0$, so we have a growing mode as well as a decaying mode, and from Eq \eqref{formula_love_magnetic}, we obtain the corresponding Love number as\footnote{\noindent In the ``up'' and ``down'' conventions, the axial gravitational Love number~\eqref{eq52} obtained using solutions of Eq~\eqref{eq=47} coincide for \(L=2\) and \(L=1\), respectively. However, according to Eq~\eqref{gtphi}, the axial Love number is defined, beginning with the quadrupolar mode, i.e. \(L\geq 2\).},
\begin{eqnarray}
    k_2=-\frac{C_1}{3 C_2}\quad\text{(up convention)}
\label{eq52}
\end{eqnarray}
On the other hand, for the `down' convention, the Hypergeometric
function associated with $r^{-L}$ is not regular at $r=b_0$, while the 
Hypergeometric function associated with the $r^{L+1}$ term is regular there for all multipole modes $L\geq2$.  Therefore, from Eq \eqref{formula_love_magnetic} the Love number is zero for all $L\geq2$ and we have
\begin{eqnarray}
    k_L=0\quad\text{(down convention)}
\label{eq53}
\end{eqnarray}
\noindent From Eq~\eqref{eq52}, we find that the ratio $\frac{C_1}{C_2}$ appearing in the expression for the TLN remains undetermined. The important point to note 
here is the fact that the Love number in the ``up'' convention is nonzero for the quadrupolar mode \(L=2\).\\
{\section{Conclusion}}
\noindent In this work, we have studied the static tidal response of two distinct spherically symmetric, static geometries -- the Bronnikov--Ellis (BE) wormhole
and the related massless braneworld black hole. 
We have obtained the corresponding scalar, static tidal Love numbers analytically, under
different continuity and boundary conditions. Further, we have discussed the axial gravitational perturbation within the framework of general relativity, restricting our analysis to the strictly static limit, $\omega=0$. Depending on non-zero choices for $\delta u_{\mu}$ and $\delta u^{\mu}$ as fundamental variables describing the fluid perturbations, the corresponding master equations differ 
and have been classified in the literature as equations in the `up' and `down' conventions, respectively. It turns out that similar to the scalar case, 
the equations for the axial perturbations, in both conventions, can be solved analytically in terms of  hypergeometric functions, for both types of geometries. 

\vspace{0.2cm}
\noindent Bronnikov--Ellis wormholes connect two asymptotic flat regions through a smooth throat. While studying scalar and axial perturbations using the proper radial coordinate, perturbations were analyzed across the entire wormhole, including the throat and both asymptotic regions. In our analysis, the tidal response of the BE wormhole is first determined by imposing continuity at the throat and, most importantly, ensuring that the asymptotic region on the other side of the throat is free of an externally applied tidal field, unlike what is done in the black hole
scenarios where an event horizon is present. The chosen conditions fix the constants in the  general solution. In both types of perturbations, the coefficients of the growing mode and decaying mode contain Gamma ($\Gamma$) functions. The Gamma-function 
properties lead to a parity-dependent pattern in the Love numbers, implying they exhibit different behavior for even and odd multipoles and decrease in magnitude, approaching zero for higher even and odd multipole orders for both perturbations.  We also analyze other possible boundary conditions and discuss
their consequences. 

\vspace{0.2cm}
\noindent Finally, we considered the zero-mass braneworld black hole 
which is directly related to the Bronnikov--Ellis geometry in the sense that
the Schwarzschild wormhole ($g_{tt}=-1$ and $g_{rr} = \left (1-\frac{2M}{r}\right )^{-1}$) is related to Schwarzschild geometry. 
Here too, we investigated both scalar and axial perturbations. For scalar and the `down convention' axial perturbation, we found that the corresponding Love numbers are zero for all multipole orders. For the 'up convention'  axial perturbation, we found the Love number is also zero for all multipole orders, except for the quadrupole mode $L=2$.

\noindent The non-zero values of
the static tidal Love numbers demonstrate that tidal fields in such a wormhole
and a black hole are capable of producing deformations. This feature seems to be different from
what we know about static Love numbers for vacuum black holes, where 
deformations caused by tidal effects are absent, thereby rendering zero value
to the TLNs.

\noindent The primary purpose of our work here is to add to
calculations on static Love numbers for a type of black hole mimicker--wormholes. The fact that the results are fully analytic is important, since in most known cases one ends up with either numerical or approximate
evaluations. We hope to address the issue of the full tidal response
calculations (i.e. including tidal dissipation) for the above as well as other 
non-vacuum wormhole and black hole geometries in diverse dimensions, 
in our future endeavours.

\

\section*{Data availability statement} The manuscript has no data associated with it.

\bibliographystyle{apsrev4-2}
\bibliography{references}

\end{document}